\documentclass[aps,pra,twocolumn,groupedaddress,superscriptaddress]{revtex4-2}
\usepackage{graphicx}
\usepackage{amssymb,amsmath}
\usepackage{xcolor}
\usepackage{bm}
\usepackage{upgreek}
\usepackage{hyperref}
\usepackage{ulem}
\usepackage{siunitx}

\begin{document}

\title{Coherent multiband dynamics of an ultracold Fermi gas \\ in a one-dimensional optical lattice}

\author{Haoyi Zhang}
\thanks{These authors contributed equally to this work.}
\affiliation{School of Physics and Astronomy, Sun Yat-Sen University, Zhuhai 519082, China}

\author{Hang Yu}
\thanks{These authors contributed equally to this work.}
\affiliation{School of Physics and Astronomy, Sun Yat-Sen University, Zhuhai 519082, China}

\author{Qinxuan Peng}
\affiliation{School of Physics and Astronomy, Sun Yat-Sen University, Zhuhai 519082, China}

\author{Bolong Jiao}
\affiliation{School of Physics and Astronomy, Sun Yat-Sen University, Zhuhai 519082, China}

\author{Jiaming Li}
\email[]{lijiam29@mail.sysu.edu.cn}
\affiliation{School of Physics and Astronomy, Sun Yat-Sen University, Zhuhai 519082, China}
\affiliation{Guangdong Provincial Key Laboratory of Quantum Metrology and Sensing, Sun Yat-Sen University, Zhuhai 519082, China}
\affiliation{Shenzhen Research Institute of Sun Yat-Sen University, Shenzhen 518057, China}
\affiliation{State Key Laboratory of Optoelectronic Materials and Technologies, Sun Yat-Sen University, Guangzhou 510275, China}

\author{Le Luo}
\email[]{luole5@mail.sysu.edu.cn}
\affiliation{School of Physics and Astronomy, Sun Yat-Sen University, Zhuhai 519082, China}
\affiliation{Guangdong Provincial Key Laboratory of Quantum Metrology and Sensing, Sun Yat-Sen University, Zhuhai 519082, China}
\affiliation{Shenzhen Research Institute of Sun Yat-Sen University, Shenzhen 518057, China}
\affiliation{State Key Laboratory of Optoelectronic Materials and Technologies, Sun Yat-Sen University, Guangzhou 510275, China}

\date{\today}

\begin{abstract}

Higher Bloch bands provide access to orbital degrees of freedom and nonequilibrium phenomena beyond the lowest-band regime.
We investigate higher-band preparation and coherent multiband dynamics of a degenerate $^{6}\mathrm{Li}$ Fermi gas in a one-dimensional optical lattice using lattice-phase control.
First, we implement a shortcut-to-adiabaticity (STA) protocol to transfer population from the ground band ($s$-band) to the first excited band ($p$-band), with a phase shift applied during the loading sequence.
The loading dynamics are quantitatively described by a mixed-state model that accounts for the initial band composition and occupied quasimomentum distribution.
Second, we use a phase-reset protocol to probe coherent multiband dynamics.
The band-mapped quasimomentum distribution develops a characteristic V-shaped branching pattern, while the population fractions of the lowest five bands oscillate as the hold time varies.
These oscillations are consistent with the mixed-state model, in which interband relative phases accumulated during the hold contribute to the observed band-population oscillations after phase reset.

\end{abstract}

\maketitle

%\section{Introduction}

\textit{Introduction---} 
Higher-band orbital physics has been extensively explored in bosonic optical lattices, where excited-band states have been prepared and manipulated to investigate multiorbital phenomena, orbital coherence, relaxation, and interaction effects~\cite{Lixp_2016,Dutta_2015,Kock_2016,Muller_2007,Wirth_2011,Soltan_2012,Olschlager_2013,Kock_2015,Hemmerich_2011,Hemmerich_2012,Paul_2013,Vargas_2021,Niu_2018,Zhou_2018,XiaoQiong_2023,Dupont_2021}. Related physics has more recently been explored in fermionic systems, including degenerate Fermi gases and Feshbach molecules in orbital lattices, with growing interest in higher-band dynamics, relaxation, and interaction effects~\cite{Kang_2018,Hachmann_2021,Kiefer_2023,Mamaev_2021,Venu_2023,Dale_2024,Yamakoshi_2016}.

Several approaches have been developed for higher-band state preparation and control, including population-swapping techniques and other band-transfer protocols~\cite{Muller_2007,Wirth_2011,Hemmerich_2011,Hemmerich_2012,Paul_2013,XiaoQiong_2023,Dupont_2021}. 
Shortcut-to-adiabaticity (STA) provides a route to rapid state preparation by engineering time-dependent controls to drive population transfer to a target band within a prescribed duration~\cite{Zhou_2018}. 
Applying STA to a degenerate Fermi gas is challenging because a single control protocol must efficiently transfer population across a broad distribution of occupied quasimomenta~\cite{Hachmann_2021,Yu_2025}.
Despite these advances, experimentally realizing rapid higher-band preparation and resolving the associated coherent multiband dynamics in a degenerate Fermi gas remain important challenges.

In this paper, we investigate higher-band preparation and coherent dynamics of a degenerate $^{6}\mathrm{Li}$ Fermi gas in a one-dimensional optical lattice through two complementary experiments. 
First, we implement a phase-engineered STA protocol building on our previous theoretical work~\cite{Yu_2025}. The protocol transfers atoms from the ground band to the first excited ($p$) band within approximately $60~\upmu\mathrm{s}$, reaching a maximum measured fraction of $45.1\pm1.1\%$. 
The loading dynamics are described by a mixed-state model that accounts for the broad quasimomentum distribution.
These results demonstrate direct and rapid preparation of a higher-band Fermi gas on a sub-$100~\upmu\mathrm{s}$ timescale.

Second, in an independent phase-reset experiment, we investigate coherent multiband dynamics following a sudden lattice phase shift. 
The band-mapped quasimomentum distribution develops a characteristic V-shaped branching pattern as the hold time increases. 
The five-band analysis also reveals oscillations in the band fractions over the same time evolution.
In the mixed-state model, the sudden phase shift displaces the lattice potential relative to the atoms, giving the initial state overlap with several bands of the displaced lattice. 
Relative phases accumulate between these band components during the hold, and their contribution appears in the measured band-fraction oscillations after the lattice phase is reset before band-mapping~\cite{Hu_2015,Yu_2023,Dong_2022,Wang_2016,Vargas_2021,Kang_2018}.
Our experimental results demonstrate rapid preparation of higher orbital states and phase-controlled multiband dynamics in a fermionic optical lattice, providing a platform for exploring orbital physics beyond the lowest-band regime~\cite{Kiefer_2023,Mamaev_2021,Venu_2023,Jackson_2023,Dale_2024,Liu_2016,Wu_2024,Lebrat_2026,Sun_2026,Siegel_2024}.

%\section{Experimental Setup}

\textit{Experimental Setup---} 
Following the experimental procedure described in Ref.~\cite{Liu_2026}, we prepare a three-dimensional (3D) spin-balanced Fermi gas of $^{6}\mathrm{Li}$ atoms in the two lowest hyperfine states, confined in a crossed optical dipole trap (ODT) at $320~\mathrm{G}$.
The typical atom number is $N\simeq3\times10^5$, with a temperature of $T\simeq0.5~T_{\mathrm{F}}$, where $T_{\mathrm{F}}$ is the Fermi temperature.
The atoms are subsequently loaded into a 1D optical lattice along the $x$ axis, formed by two 1064-nm laser beams intersecting at an angle of $2\theta=20^\circ$, giving a lattice spacing of $d=3.06~\upmu\mathrm{m}$ and a recoil energy of $E_\text{R}/h=883.5~\mathrm{Hz}$.
The lattice depth is characterized by $s=V_0/E_\text{R}$, with a target depth of $s=80$.
{The lattice configuration and experimental parameters follow Refs.~\cite{Gong_2023,Yu_2026}, while the optical setup for implementing the lattice-phase shift is shown in Appendix~\ref{app:exp}.}

After the lattice depth reaches $s=80$ and the crossed optical dipole trap is removed, the lattice depth is adiabatically reduced to $s=8$ over $230~\mathrm{ms}$, held for $10~\mathrm{ms}$, and then ramped back to $s=80$.

The magnetic field is subsequently ramped to $528~\mathrm{G}$, where the interspin $s$-wave interaction is strongly suppressed, before the STA control sequence is applied.

\begin{figure}[htbp]     
	\centering		
        \includegraphics[width=\columnwidth, angle=0, scale=1]{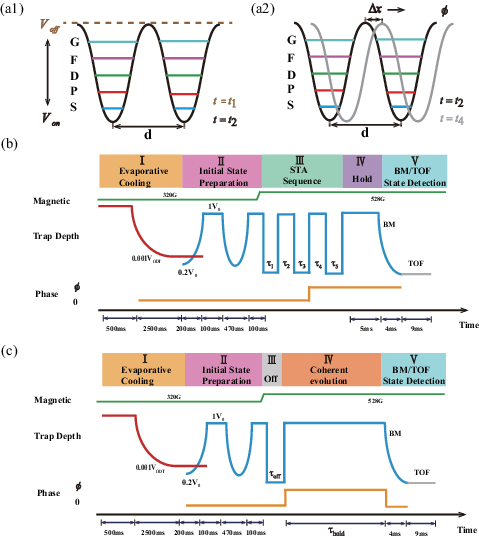}                   		
        \caption{
        Experimental protocols for multiband state manipulation.
        (a1) Schematic of the lattice-on and lattice-off potentials.
        (a2) Schematic of the lattice phase switching, where a phase shift $\phi$ displaces the lattice potential by $\Delta x$.
        (b) Experimental sequence for Experiment 1.
        Stages I and II show the evaporative cooling and initial-state preparation, followed by the five-segment STA loading sequence (III), the post-sequence hold (IV), and the final band-mapping and time-of-flight (TOF) detection (V).
        (c) Experimental sequence for Experiment 2.
        Stages I and II are identical to those in (b), followed by the lattice-off interval (III), coherent evolution in the phase-shifted lattice (IV), and band-mapping/TOF detection after resetting the lattice phase to zero (V).
        The magnetic-field sequence is common to both experiments.
        }  
	    \label{exp_timing}
	\centering
\end{figure}

We experimentally implement the STA loading protocol shown in Fig.~\ref{exp_timing}(b), using optimized piecewise-constant control of the lattice depth and phase developed in Ref.~\cite{Yu_2025} to maximize the final $p$-band population.
The sequence consists of five segments with durations $[\tau_1,\tau_2,\tau_3,\tau_4,\tau_5]=[22,15,5,9,9]~\upmu\mathrm{s}$.
A sudden lattice phase shift of $\phi=0.57~\mathrm{rad}$ is introduced at the beginning of the fourth segment, as detailed in Appendix~\ref{app:exp}.
Defining the cumulative segment boundaries by $t_0=0$ and $t_k=\sum_{j=1}^{k}\tau_j$, the Hamiltonian during the STA sequence is
\begin{equation}
\hat{H}_{\mathrm{STA}}(t)=
\begin{cases}
\hat{H}_s, & t_0 \leq t < t_1,\\
\hat{H}_0, & t_1 \leq t < t_2,\\
\hat{H}_s, & t_2 \leq t < t_3,\\
\hat{H}_\phi, & t_3 \leq t < t_4,\\
\hat{H}_s, & t_4 \leq t \leq t_5.
\end{cases}
\label{eq:sta_piecewise_hamiltonian}
\end{equation}
where $\hat{H}_s$ describes the lattice-off stage, $\hat{H}_0=\hat{H}_o(0)$ describes the unshifted lattice, and $\hat{H}_\phi=\hat{H}_o(\phi)$ describes the displaced lattice.
Further details of these Hamiltonians are given in Appendix~\ref{app:model}.
After the fifth segment, the lattice is ramped back up to $s=80$ while retaining the phase $\phi$, followed by a short hold before band mapping. 
The lattice ramp-up preserves the band populations, and both the ramp-up and the subsequent hold are included in the theoretical evolution.
The resulting band populations are measured using the band-mapping technique~\cite{Greiner_2001,Kohl_2005,Gong_2023}.

To further investigate the band dynamics induced by the phase shift, we apply a phase-reset protocol to the same initial state, as shown in the lower branch of Fig.~\ref{exp_timing}(b). 
Taking $t=0$ as the beginning of this protocol, the Hamiltonian is
\begin{equation}
\hat{H}_{\mathrm{PR}}(t)=
\begin{cases}
\hat{H}_s, & 0 \leq t < \tau_{\mathrm{off}},\\
\hat{H}_\phi, & \tau_{\mathrm{off}} \leq t < \tau_{\mathrm{off}}+\tau_{\mathrm{hold}}.
\end{cases}
\label{eq:phase_reset_piecewise_hamiltonian}
\end{equation}
where $\tau_{\mathrm{off}}=20~\upmu\mathrm{s}$ and $\tau_{\mathrm{hold}}$ is varied experimentally.
After the hold, the lattice phase is reset to zero, followed by band mapping to measure the band populations in the unshifted-lattice basis.

For both protocols, the lattice is ramped down adiabatically in $4~\mathrm{ms}$ for band mapping, followed by a $9~\mathrm{ms}$ time-of-flight expansion before absorption imaging. 
The column-density distributions are integrated along the radial ($z$) direction to obtain one-dimensional axial density profiles.
Each data point is obtained by averaging 16 experimental realizations.

%\section{Data Analysis and Results}

\begin{figure}[htbp]
    \centering
        \includegraphics[width=\columnwidth, angle=0, scale=0.95]
        {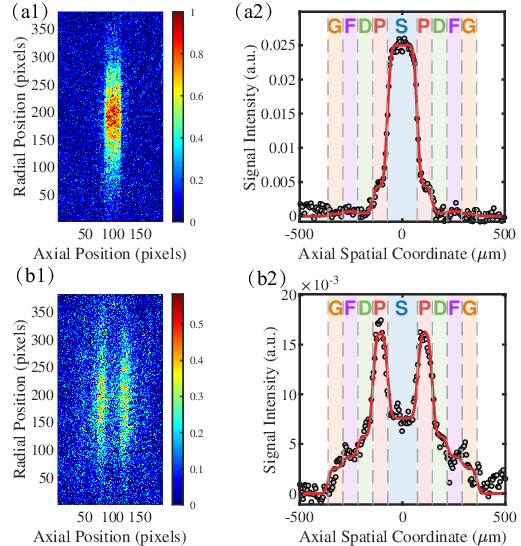}
        \caption{
        Band mapping measurements and 1D population profiles for (a) the initial state and (b) the state after STA control. 
        (a1) and (b1) show 2D column densities mapping the $n\mathrm{th}$ Bloch band into the $n\mathrm{th}$ Brillouin zone (BZ). 
        (a2) and (b2) show the corresponding integrated 1D axial profiles. 
        Shaded intervals denote the 1st to 5th BZs ($s$ through $g$), with red solid lines showing the five-band fits. 
        Each image is averaged over 16 independent experimental realizations.
        }
        \label{BMdata}
    \centering
\end{figure}

\textit{Data Analysis and Results---} 
As shown in Fig.~\ref{BMdata}(a1), the initial state is strongly concentrated in the central Brillouin-zone region, consistent with the predominantly $s$-band character of the prepared state. 
After the complete nonadiabatic sequence [Fig.~\ref{BMdata}(b1)], the $p$-band contribution becomes the dominant excited-band population, appearing as pronounced symmetric features on both sides of the central Brillouin zone.

At $s=80$, the lowest five bands retain well-defined localized orbital character corresponding to the $s$, $p$, $d$, $f$, and $g$ states, respectively, and are therefore used for the quantitative population analysis. We fit the measured profiles with five band templates. In terms of the normalized band fractions, the five-band profile is
\begin{equation}
F_{\rm 5B}(x)
=
\sum_{n=1}^{5}P_n\mathcal{B}_n(x),
\label{eq:five_band_fit}
\end{equation}
where $P_n$ denotes the fractional population of the $n$th band within the lowest five bands. We first fit the five template amplitudes $A_n$ to the measured profile and then normalize them as $P_n=A_n/\sum_{j=1}^{5}A_j$. The function $\mathcal{B}_n(x)$ describes the broadened spatial profile associated with the $n$th BZ region~\cite{Gong_2023},
\begin{equation}
\begin{aligned}
\mathcal{B}_n(x)
&=
\sum_{\eta=\pm1}
\Bigg[
\operatorname{Erf}\!\left(
\frac{n\Delta/2+\eta(x-x_c)}
{\sqrt{2}\sigma}
\right) \\
&\qquad -
\operatorname{Erf}\!\left(
\frac{(n-1)\Delta/2+\eta(x-x_c)}
{\sqrt{2}\sigma}
\right)
\Bigg],
\end{aligned}
\label{eq:band_profile}
\end{equation}
where $x_c$ is the center of the atomic cloud, $\Delta$ is the spatial width corresponding to the first Brillouin zone, and $\sigma$ characterizes the effective broadening of the band mapping features. 
{The parameters $\Delta$ and $\sigma_0$ are calibrated from the initial $s$-band dominated profile, yielding $\Delta=120.8\pm1.6~\mu\mathrm{m}$ and $\sigma_0=15.4\pm1.04~\mu\mathrm{m}$.}
The same fitting procedure is then used to extract the band populations throughout the control sequence.
For each data point, 16 experimental realizations are averaged before fitting, and the error bars denote the $1\sigma$ uncertainties obtained from fitting the averaged profiles.
{Applying this fitting procedure to the initial-state profile gives an $s$-band fraction of $82.5\pm1.0\%$.}

The optimized control sequence gives a maximum $p$-band population of approximately $51\%$ in the mixed-state model. 
To account for possible deviations from the ideal control sequence due to finite switching times, we experimentally test global time-scaling factors of $0.8$, $0.9$, and $1.0$ and measure the resulting final band populations~\cite{Kohl_2014}.
{The measured p-band fraction is $42.7\pm0.17\%$ for a scaling factor of 0.8 and reaches $45.1\pm1.1\%$ for a factor of 0.9, whereas the original sequence with a factor of 1.0 yields approximately 36\%.
We therefore use a global rescaling factor of 0.9 for subsequent measurements of the band-population dynamics, as it gives the highest p-band fraction among the three tested scaling factors.}

\begin{figure}[htbp]     
    \centering        
        \includegraphics[width=\columnwidth,angle=0]     
        {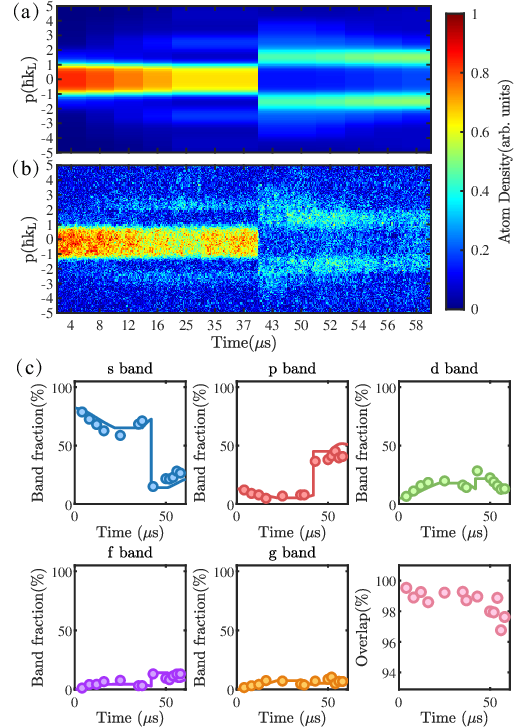}         
        \caption{         
            Simulated (a) and experimental (b) quasimomentum distributions as a function of evolution time during the optimized STA sequence.           
            (c) Time evolution of the extracted populations in the lowest five bands.         
            The lower-right panel shows $\mathcal{F}_{\rm pop}$ between experiment and simulation.         
            Open circles denote experimental data, and solid lines denote mixed-state model calculations.         
            Error bars denote 1$\sigma$ fit uncertainties.         
            }         
        \label{evolution_rawdata}     
    \centering
\end{figure}

Figure~\ref{evolution_rawdata} shows the simulated (a) and experimental (b) quasimomentum distributions during the rescaled STA sequence, respectively, with two additional experimental measurements extending the time window to $58~\upmu\mathrm{s}$.
During the $\tau_1$--$\tau_3$ stages, the experimental quasimomentum distribution remains predominantly confined to the central Brillouin zone, while the corresponding band populations in Fig.~\ref{evolution_rawdata}(c) are redistributed mainly between the $s$ and $d$ bands, with only a small $p$-band population. 
At $t_\phi\simeq38~\upmu\mathrm{s}$ on the rescaled experimental time axis, the $\tau_4$ stage begins with a sudden lattice phase shift of $\phi=0.57~\mathrm{rad}$.
The quasimomentum distribution then undergoes an abrupt splitting and rapidly extends into higher Brillouin zones, while the $p$-band population in Fig.~\ref{evolution_rawdata}(c) increases sharply.
At the effective sequence endpoint of $54~\upmu\mathrm{s}$, the $p$-band fraction reaches its maximum measured value of $45.1\pm1.1\%$, while the $s$-band fraction decreases to $21.6\pm0.4\%$.
The remaining population is distributed among the higher bands.

To quantify the agreement between experiment and theory, we use the population-distribution overlap
\begin{equation}
\mathcal{F}_{\rm pop}(t)
=
\left[
\sum_{n\in\{s,p,d,f,g\}}
\sqrt{
P_n^{\rm exp}(t)
P_n^{\rm th}(t)
}
\right]^2,
\label{eq:population_overlap}
\end{equation}
where $P_n^{\rm exp}(t)$ and $P_n^{\rm th}(t)$ are the experimentally extracted and theoretically calculated band fractions, respectively. 
As shown in the lower right panel of Fig.~\ref{evolution_rawdata}(c), $\mathcal{F}_{\rm pop}$ remains above $96\%$ throughout the measured evolution, indicating good quantitative agreement between the experimental and calculated band population dynamics.

The measured final $p$-band fraction remains below the maximum value predicted by the mixed-state model, despite the global time rescaling. The global time rescaling provides an empirical correction for the effective timing mismatch between the nominal control sequence and its experimental implementation. However, the spatial inhomogeneity of the lattice depth arising from the Gaussian beam envelope is not included in the present calculation. Atoms at different positions therefore experience different control dynamics, which may contribute to the remaining difference between the measured and calculated transfer efficiencies. {The radial time-of-flight temperature also shows no appreciable increase between the measurement before the STA sequence and that during the hold after the fifth segment (see Appendix ~\ref{app:tem}).}

%The key idea of obtain high loading effencieny in our method is suddenly shifting the lattice phase to break the inversion symmetry of the lattice potential, which enables direct coupling between the $s$ and $p$ bands. Such shifting is a coherent process that generates interband coherence in the new eigenbasis of the phase-shifted lattice Hamiltonian. To test this idea, we use the phase reset protocol described above. 

\begin{figure}[htbp]
    \centering
        \includegraphics[width=\columnwidth, angle=0]
        {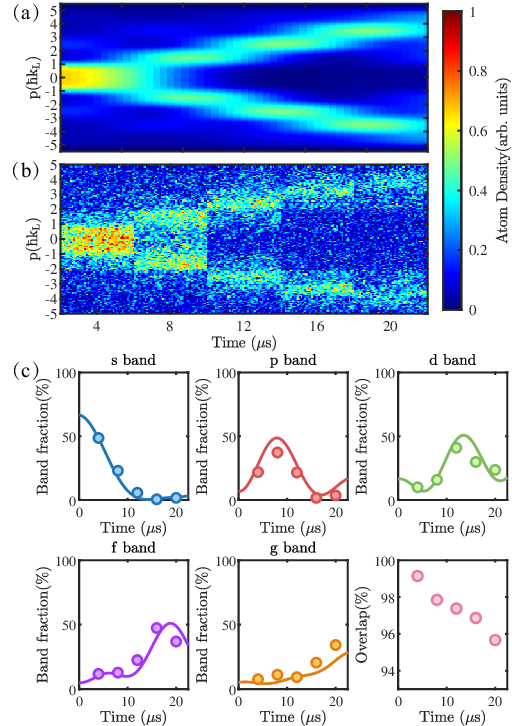}
       \caption{
        Simulated (a) and experimental (b) quasimomentum distributions as a function of $\tau_{\mathrm{hold}}$ during the phase-reset protocol.
        (c) Time evolution of the extracted populations in the lowest five bands.
        The lower-right panel shows $\mathcal{F}_{\rm pop}$ between experiment and simulation.
        Open circles denote experimental data, and solid lines denote mixed-state model calculations.
        Error bars denote $1\sigma$ fit uncertainties.
        }     
        \label{Exp_second}
    \centering
\end{figure}

Figure~\ref{Exp_second} presents the results of the phase-reset experiment, showing the simulated (a) and experimental (b) quasimomentum distributions and the corresponding populations of the lowest five Bloch bands (c) as functions of the hold time $\tau_{\mathrm{hold}}$.
Unlike Fig.~\ref{evolution_rawdata}, which shows the complete five-segment sequence and the extended measurement window, the time axis here is referenced to the sudden phase shift, with $\tau_{\mathrm{hold}}=0$ corresponding to the phase switch.
Starting from a distribution concentrated mainly within the central BZ, the quasimomentum distribution continuously spreads toward higher BZs with increasing $\tau_{\mathrm{hold}}$, forming a characteristic V-shaped branching pattern. 
Different bands dominate the distribution at different hold times, as quantified by the corresponding band populations in Fig.~\ref{Exp_second}(c).
The simulation uses the original evolution time without the rescaling factor applied to the five-segment sequence. 
Unlike the five-segment STA sequence, which involves multiple lattice switching events, the phase-reset protocol requires only a single lattice turn-on after the initial lattice-off interval.
Therefore, the cumulative effect of finite AOM switching times is expected to be less pronounced in this protocol. 
$\mathcal{F}_{\rm pop}$ remains above $94\%$ throughout the measured evolution, indicating good quantitative agreement between the experiment and the mixed-state model.

The observed band-population oscillations are consistent with coherent evolution following a physical change in the lattice potential.
In the model, the initial Fermi gas is an incoherent mixture in the eigenbasis of the unshifted lattice Hamiltonian $\hat{H}_0$.
After evolution under the lattice-off Hamiltonian $\hat{H}_s$ for a duration $\tau_{\mathrm{off}}$, the phase-shifted lattice is switched on.
The state is then expressed in the eigenbasis of $\hat{H}_\phi$, where off-diagonal interband elements generally appear in the density matrix.
During the subsequent evolution under the time-independent $\hat{H}_{\phi}$, these components accumulate relative phases determined by the energy differences between the lattice bands.
Resetting the lattice phase to zero before detection allows these accumulated phases to be revealed as observable oscillations of the band populations in the unshifted-lattice basis.

At fixed quasimomentum $q$, the model gives the fractional population of the $n$th band in the unshifted-lattice basis after phase reset as
\begin{equation}
\begin{aligned}
P_n(\tau_{\mathrm{hold}})
&=
\sum_{m,m'}
M_{nm}
M_{nm'}^{*}
\rho_{mm'}^\phi(0)
\\
&\qquad\times
e^{-i(E_{m,\phi}-E_{m',\phi})\tau_{\mathrm{hold}}/\hbar},
\end{aligned}
\label{eq:phase_quench_population_main}
\end{equation}
where $M_{nm}=\langle n,0|m,\phi\rangle$ denotes the overlap between the eigenstates of $\hat{H}_0$ and $\hat{H}_\phi$ at a fixed quasimomentum, with the $q$ dependence suppressed. The element $\rho_{mm'}^\phi(0)$ denotes the density-matrix element in the shifted-lattice basis at the beginning of the hold time, after the initial lattice-off evolution. Equation~\ref{eq:phase_quench_population_main} gives the band population in a single quasimomentum sector. Averaging over the weights $C_{\mathrm{in}}(q)$ gives the ensemble band fraction, as derived in Appendix~\ref{app:phase_reset}. Within the model, terms with $m\neq m'$ acquire relative phases during the static hold and contribute to the measured band-population oscillations after phase reset.

%\section{Conclusion}

\textit{Conclusion---} We have demonstrated rapid manipulation of higher orbital bands in a fermionic optical lattice. An optimized control sequence for the lattice depth and phase increases the $p$-band fraction within the lowest five bands to $45.1\pm1.1\%$ at the effective sequence endpoint of $54~\upmu\mathrm{s}$. The observed multiband dynamics are consistent with the mixed-state model that accounts for the initial band composition and occupied quasimomentum distribution. Spatial inhomogeneity of the lattice depth may contribute to the remaining difference between the measured and calculated $p$-band fractions.

In an independent phase-reset experiment, we investigated the multiband dynamics induced by a sudden lattice phase shift.
The resulting quasimomentum distributions and band populations exhibit pronounced time-dependent oscillations, consistent with the predictions of the mixed-state model.
These oscillations arise from the coherent evolution of interband components under the phase-shifted lattice Hamiltonian, with the accumulated relative phases revealed by resetting the lattice phase before band mapping.

Our results establish a phase-controlled approach to the manipulation and detection of multiband dynamics in a fermionic optical lattice. 
Extending these protocols to the interacting regime could enable future studies of interaction-induced orbital relaxation, dephasing, and correlated higher-band dynamics.

%\section{Acknowledgments}

\textit{Acknowledgments---}
We thank Mr. Liao Sun for collecting the experimental data.
This work was supported by NSFC under Grant Nos. 12574302 and 12174458.

%\section{DATA AVAILABILITY}
\textit{Data Availability.}
The data that support the findings of this article are not publicly available. 
The data are available from the authors upon reasonable request.

\newpage

\appendix

\section{Experimental apparatus}
\label{app:exp}

\begin{figure}[htbp]
    \centering
        \includegraphics[width=\columnwidth, angle=0, scale=0.9]{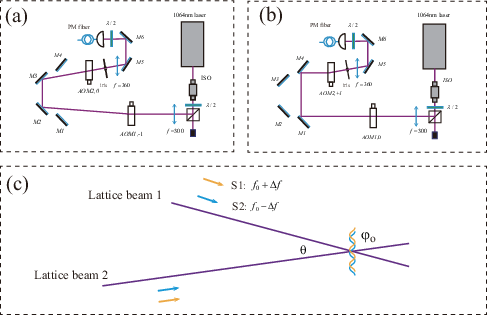}
        \caption{
        Optical setup for implementing the lattice-phase quench.
        (a),(b) Two optical routing states selected by AOM switching.
        (c) Geometry of the two intersecting lattice beams and the optical path-length imbalance between the two arms.
        }
        \label{fre_shift2}
    \centering
\end{figure}

We implement the lattice-phase quench by rapidly switching between two optical routing states [Fig.~\ref{fre_shift2}(a) and (b)].
Phase-stable radio-frequency sources drive the two acousto-optic modulators, AOM1 and AOM2.
The selected diffraction orders set the optical frequency of the light coupled into a polarization-maintaining fiber to $f_0+\Delta f$ in S1 and $f_0-\Delta f$ in S2.
Here $f_0$ is the reference optical frequency of the common 1064-nm beam.
The AOM switching time is approximately $0.8~{\rm \upmu s}$.

A polarizing beam splitter (PBS) divides the fiber output into two lattice beams, which share the same optical frequency in each routing state.
The common frequency differs by $\delta f=2\Delta f$ between S1 and S2, giving an optical wave-number difference of
\begin{equation}
\delta k = \frac{2\pi\delta f}{c}.
\end{equation}
Let $L_1$ and $L_2$ denote the optical path lengths from the PBS to the atoms along the two lattice arms [Fig.~\ref{fre_shift2}(c)].
The optical path imbalance is
\begin{equation}
\Delta L = |L_1-L_2|.
\end{equation}
Switching between the two states changes the relative optical phase of the lattice beams at the atoms by an amount
\begin{equation}
\Delta\varphi_{\mathrm{opt}}
=
\delta k\,\Delta L
=
\frac{2\pi\delta f}{c}\Delta L.
\label{eq:appendix_optical_phase}
\end{equation}

Given the lattice potential $V(x)=V_0\cos^2(k_Lx+\phi)$, the optical phase difference enters the potential as $2\phi$. 
Therefore, the lattice phase shift used in the Hamiltonian is
\begin{equation}
\phi_0
=
\frac{\Delta\varphi_{\mathrm{opt}}}{2}
=
\frac{\pi\delta f}{c}\Delta L.
\label{eq:appendix_phase_shift}
\end{equation}
In the experiment, the effective optical frequency difference is $\delta f=160~\mathrm{MHz}$ and the measured path imbalance is $\Delta L=34\pm1~\mathrm{cm}$, giving
\begin{equation}
\phi_0=0.57\pm0.02~\mathrm{rad}.
\end{equation}

After the switching event, the two lattice beams have no intentional residual frequency detuning.
The phase quench therefore produces a sudden displacement of the standing
wave rather than a continuously moving lattice. 
Any residual detuning is minimized using phase-stable RF sources and verified from the static interference phase of the lattice beams.

The spatial displacement associated with the phase quench is
\begin{equation}
\Delta x = \frac{|\phi_0|}{k_L}.
\end{equation}

\section{Theoretical Framework and Optimization Protocol}
\label{app:model}

We summarize the theoretical framework used to optimize the STA loading sequence for transferring a degenerate Fermi gas from the ground $s$-band to the $p$-band~\cite{Yu_2025}.
The lattice-off and lattice-on configurations are described by
\begin{equation}
\hat{H}_s
=
\frac{\hat{p}^2}{2m},
\qquad
\hat{H}_o(\phi)
=
\frac{\hat{p}^2}{2m}
+
sE_R
\cos^2\left(\frac{\pi x}{d}+\phi\right),
\label{eq:app_hamiltonian}
\end{equation}
where $s=V_0/E_R$ is the dimensionless lattice depth, $E_R=\hbar^2k_L^2/(2m)$ is the recoil energy, $k_L=\pi/d$ is the lattice wave number, and $\phi$ denotes the spatial phase of the lattice.

The short lattice pulses can be viewed qualitatively as phase-grating operations, although the quantitative evolution retains the kinetic term~\cite{Raman_1935,Liuxx_2011,Yue_2013}.
For an inversion-symmetric lattice, the coupling between the $s$ and $p$ bands is constrained by their opposite parity at inversion-symmetric quasimomenta. A nonzero lattice phase shifts the inversion center relative to the original coordinate frame, thereby modifying the interband coupling matrix elements~\cite{Niu_2018}. 

The STA loading sequence consists of alternating lattice-off and lattice-on stages. 
The corresponding evolution operator is
\begin{equation}
\hat{U}_{\mathrm{load}}
=
e^{-i\hat H_k \tau_k/\hbar}
\cdots
e^{-i\hat H_2\tau_2/\hbar}
e^{-i\hat H_1\tau_1/\hbar},
\label{eq:app_evolution_operator}
\end{equation}
where $\hat{H}_k\in\{\hat{H}_s,\hat{H}_o(\phi_k)\}$ and $\tau_k$ denotes the duration of the $k$th stage, respectively.
The initial density operator is constructed from the measured
band fractions and the occupied quasimomentum ensemble,
\begin{equation}
\hat{\rho}_{\mathrm{in}}
=
\sum_{j=1}^{27} C_{\mathrm{in}}(q_j)
\left[
0.825|s,q_j\rangle\langle s,q_j|
+
0.175|p,q_j\rangle\langle p,q_j|
\right],
\end{equation}
where $C_{\mathrm{in}}(q_j)=1/27$ for the equally spaced
quasimomentum points in the first Brillouin zone.

After the loading sequence, the evolved state is
\begin{equation}
\hat{\rho}_e
=
\hat{U}_{\mathrm{load}}
\hat{\rho}_{\mathrm{in}}
\hat{U}_{\mathrm{load}}^\dagger.
\end{equation}
The optimization target is the $p$-band fraction normalized
within the lowest five bands,
\begin{equation}
F_5
=
\frac{
\operatorname{Tr}(\hat{\Pi}_p\hat{\rho}_e)
}{
\operatorname{Tr}(\hat{\Pi}_5\hat{\rho}_e)
},
\end{equation}
where
\begin{equation}
\hat{\Pi}_p
=
\sum_{j=1}^{27}|p,q_j\rangle\langle p,q_j|,
\end{equation}
and
\begin{equation}
\hat{\Pi}_5
=
\sum_{n\in\{s,p,d,f,g\}}
\sum_{j=1}^{27}
|n,q_j\rangle\langle n,q_j|.
\end{equation}
The durations of the five segments are optimized within prescribed bounds using the L-BFGS algorithm, with gradients evaluated through automatic differentiation in PyTorch~\cite{Paszke_2019}.
The lattice phase is fixed at $\phi=0.57~\mathrm{rad}$ during the optimization.

\section{Phase-reset dynamics}
\label{app:phase_reset}

%\subsection{General multiband evolution and projection}

The phase-reset protocol isolates the dynamics generated by the sudden lattice phase shift. Let $\hat{H}_0$ and $\hat{H}_\phi$ denote the unshifted and phase-shifted lattice Hamiltonians, respectively,
\begin{equation}
\hat{H}_0
=
\hat{H}_{o}(0),
\qquad
\hat{H}_\phi
=
\hat{H}_{o}(\phi).
\label{eq:H0_Hphi}
\end{equation}
The Bloch eigenstates of $\hat{H}_0$ and $\hat{H}_\phi$ are denoted by $|n,0;q\rangle$ and $|m,\phi;q\rangle$, respectively, where $n$ and $m$ label the Bloch bands and $q$ denotes the quasimomentum.

The initial state is modeled as an incoherent mixture in the band basis of $\hat{H}_0$.
For each quasimomentum $q$, the corresponding band density matrix is
\begin{equation}
\hat{\rho}_0(q)
=
\sum_n P_n^{(0)}
|n,0;q\rangle
\langle n,0;q|,
\label{eq:phase_rho_initial_q}
\end{equation}
where $P_n^{(0)}$ denotes the initial population of the $n$th band, determined from the initial band-mapping measurements in Fig.~\ref{BMdata}(a).
We assume these band populations to be independent of quasimomentum and describe the initial quasimomentum ensemble by the weights $C_{\mathrm{in}}(q)$.
The full initial density operator is obtained by averaging the quasimomentum-resolved density matrices with $C_{\mathrm{in}}(q)$,
\begin{equation}
\hat{\rho}_0
=
\sum_q C_{\mathrm{in}}(q)\hat{\rho}_0(q).
\label{eq:phase_rho_initial}
\end{equation}
In the present calculation, quasimomentum states are sampled with equal weight, such that $C_{\mathrm{in}}(q)=1/N_q$.
Following the initial lattice-off evolution under $\hat{H}_s$ for a duration $\tau_{\mathrm{off}}$, the state is expressed in the eigenbasis of $\hat{H}_\phi$, where off-diagonal interband components generally appear,
\begin{equation}
\begin{aligned}
\rho_{mm'}^\phi(q,0)
={}&\langle m,\phi;q|U_s(q,\tau_{\mathrm{off}})\rho_0(q)\\
&\quad\times U_s^\dagger(q,\tau_{\mathrm{off}})|m',\phi;q\rangle.
\end{aligned}
\label{eq:rho_phase_basis}
\end{equation}
Here, $\hat{U}_s(q,\tau_{\mathrm{off}})= \exp[-i\hat{H}_s(q)\tau_{\mathrm{off}}/\hbar]$ denotes the evolution operator during the initial lattice-off interval in the quasimomentum sector $q$.
During the hold time, the system evolves under the time-independent Hamiltonian $\hat{H}_\phi$. 
For each quasimomentum $q$, the density matrix elements therefore evolve according to
\begin{equation}
\rho_{mm'}^\phi(q, \tau_{\mathrm{hold}})
=
\rho_{mm'}^\phi(q,0)
e^{-i[E_{m,\phi}(q)-E_{m',\phi}(q)]\tau_{\mathrm{hold}}/\hbar}.
\label{eq:rho_phase_evolution}
\end{equation}
Thus, the off-diagonal terms with $m\neq m'$ acquire time-dependent relative phases determined by the energy differences between the phase-shifted Bloch bands.

Before detection, the lattice phase is reset to zero, and the evolved state is projected onto the eigenbasis of $\hat{H}_0$. Defining the overlap between the two band bases at a given quasimomentum $q$ as
\begin{equation}
M_{nm}^{(q)}
=
\langle n,0;q|m,\phi;q\rangle,
\label{eq:basis_overlap}
\end{equation}
the theoretical fraction of the $n$th band is obtained by averaging the projected band fractions over the occupied quasimomentum sectors $q$ with weights $C_{\mathrm{in}}(q)$,
\begin{equation}
\begin{aligned}
P_n(\tau_{\mathrm{hold}})
&=
\sum_q C_{\mathrm{in}}(q)
\sum_{m,m'}
M_{nm}^{(q)}
M_{nm'}^{(q)*}
\rho_{mm'}^\phi(q,0)
\\
&\qquad\times
e^{-i[E_{m,\phi}(q)-E_{m',\phi}(q)]
\tau_{\mathrm{hold}}/\hbar}.
\end{aligned}
\label{eq:phase_quench_population}
\end{equation}

The oscillatory contributions to the measured band populations arise from the off-diagonal terms with $m\neq m'$.
During the hold time, these terms acquire relative phases, which are converted into population oscillations upon projection onto the original $\hat{H}_0$ basis.

\section{Thermal stability and axial excitation energy}
\label{app:tem}

We characterize the gas by its radial time-of-flight temperature, measured using the procedure established in Ref.~\cite{Yu_2026}. The radial cloud size $\sigma_z(\tau)$ measured after different expansion times $\tau$ follows
\begin{equation}
\sigma_z^2(\tau)
=
\sigma_{z0}^2
+
\frac{k_B T_{\mathrm{tof}}}{m}\tau^2,
\label{eq:ballistic_expansion_app}
\end{equation}
where $\sigma_{z0}$ is the \textit{in situ} radial cloud size and $T_{\mathrm{tof}}$ is the radial time-of-flight temperature.

Before the five-segment STA sequence, the extracted radial temperature is $T_{\mathrm{tof}}=0.510\pm0.003~\upmu\mathrm{K}$. During the hold after the fifth segment, following restoration of the lattice to $s=80$, it is $0.497\pm0.003~\upmu\mathrm{K}$. 
The quoted uncertainties are obtained from fitting the radial time-of-flight data.
These measurements provide no evidence for appreciable radial heating between the two measurement times.

While the radial temperature shows no appreciable increase, the shortcut sequence strongly modifies the axial orbital state.
We characterize this excitation through the mean axial band energy,
\begin{equation}
E_{\mathrm{axial}}(t)
=
\sum_{n=1}^{5} P_n(t)\overline{E}_n,
\label{eq:axial_band_energy}
\end{equation}
where $P_n(t)$ is the experimentally measured population of the $n$th band and $\overline{E}_n$ is its corresponding band energy averaged over the first Brillouin zone. The band energies are calculated for the lattice depth $s=80$, with the energy zero set at the zero of the lattice potential. The error bars are obtained by propagating the fitting uncertainties of the measured band populations.

\begin{figure}[htbp]
    \centering
        \includegraphics[width=\columnwidth, angle=0, scale=0.9]{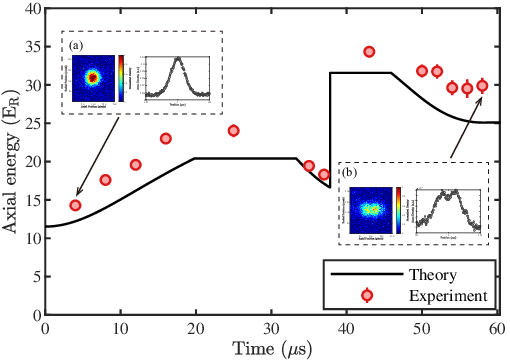}
        \caption{
        Axial band energy during the shortcut sequence.
        Main panel: mean axial band energy $E_{\mathrm{axial}}/E_R$ as a function of evolution time $t$.
        Red points are obtained from the measured band populations, and the black solid curve shows the mixed-state calculation.
        Insets: 2D TOF density images and corresponding 1D axial profiles after approximately $6~\mathrm{ms}$ of direct TOF expansion for (a) the initial state and (b) the final state.
        }
        \label{p:tem}
    \centering
\end{figure}

As shown in Fig.~\ref{p:tem}, the mean axial band energy increases from approximately $12E_R$ for the initial state to about $32E_R$ during the shortcut sequence, consistent with the trend predicted by the mixed-state calculation (solid black curve).
This increase reflects the transfer of population from the initial $s$-band to higher bands during the shortcut sequence.

The axial time-of-flight profiles provide complementary information on the character of the excited state. The insets in Fig.~\ref{p:tem} were obtained in separate direct-release measurements, omitting the $4~\mathrm{ms}$ band-mapping ramp and using a subsequent $6~\mathrm{ms}$ TOF. Under these experimental conditions, the initial-state distribution is single-peaked and centered at zero axial momentum [Fig.~\ref{p:tem}(a)]. After the shortcut sequence, a bimodal distribution with a pronounced minimum at zero axial momentum emerges [Fig.~\ref{p:tem}(b)]. This structure is consistent with the odd parity of the $p$-band orbital ~\cite{Hachmann_2021}. The increased axial band energy and characteristic momentum-space structure are consistent with substantial $p$-band excitation, rather than simple thermal broadening of the axial distribution.

\end{document}